\documentclass[12pt]{article}

\usepackage[a4paper,margin=2cm]{geometry}
\usepackage[T1]{fontenc}
\usepackage[utf8]{inputenc}
\usepackage{lmodern}
\usepackage{setspace}
\usepackage{amsmath,amssymb}
\usepackage{graphicx}
\usepackage{booktabs}
\usepackage{array}
\usepackage{tabularx}
\usepackage{makecell}
\usepackage{tikz}
\usepackage[labelfont=bf,font=small]{caption}
\usepackage{cite}
\usepackage{url}
\usepackage{placeins}
\usepackage[hidelinks]{hyperref}
\usepackage{orcidlink}
\usepackage{etoolbox}
\AtBeginEnvironment{thebibliography}{\setlength{\itemsep}{1pt}}

\renewcommand{\arraystretch}{1.15}

\begin{document}

\begin{center}
{\LARGE\bfseries Flash timing shapes decoder transfer across stimulus codes in c-VEP brain–computer interfaces\par}
\vspace{1em}
{\large Soroush Zare$^{1,*}$\,\orcidlink{0009-0005-2752-0887} and Ye Sun$^{1,2}$\,\orcidlink{0000-0003-1086-8017}\par}
\vspace{0.5em}
{\small $^{1}$Department of Mechanical and Aerospace Engineering, University of Virginia, Charlottesville, VA 22904, USA\par
$^{2}$Department of Electrical and Computer Engineering, University of Virginia, Charlottesville, VA 22904, USA\par
$^{*}$Corresponding author. E-mail: soroush@virginia.edu\par}
\end{center}

\vspace{1em}
\noindent\textbf{Abstract}

\noindent\textit{Objective.} Brain--computer interfaces based on code-modulated visual evoked potentials (c-VEPs) require calibration for each new user and each new set of stimulus codes, which limits their flexibility.
This study aims to understand central questions regarding cross-user, cross-stimulus decoder transfer, i.e., which parts of a reconvolution decoder benefit from individual calibration and how flash timing affects the reuse of the learned temporal response across codes.
\textit{Approach.} The decoder was evaluated in terms of a spatial filter, which forms a weighted sum of the electroencephalography (EEG) channels, and a temporal response, which predicts the waveform evoked by a flash sequence.
In three public datasets analyzed, each part was estimated from the target user or from other users at matched training sizes.
The flash timing in the training codes was analyzed, and its effect on decoding was
tested in simulations and recorded EEG.
\textit{Main results.} Without target-user calibration, mean accuracy on 31.5\,s Gold-code trials was 91.0\% for new users and 92.4\% for codes held out of training (chance 5\%).
On 2.2\,s trials from new users, accuracy was 84.4\% from m-sequence to burst codes and 72.2\% in reverse (chance 25\%).
At the largest matched training sizes, individual spatial filters improved accuracy by 2.3 to 11.6 percentage points.
Individual temporal responses improved accuracy by 2.3 to 11.3 percentage points within a code book but not detectably across the two code families.
In the tested burst codes, every flash had the same duration, so onset and offset responses could not be estimated separately.
This reproduced much of the transfer loss from burst to m-sequence codes in
simulation, with partial support from recorded EEG.
\textit{Significance.}
The timing of the training codes can determine which response components a decoder learns for
reuse with new codes.
The planned code book and trial window can be assessed before EEG collection to determine whether onset and offset responses can be estimated separately.

\vspace{0.5em}

\section{Introduction}

Brain--computer interfaces (BCIs) can enable people with severe motor impairments a way to communicate without using muscle activity as the control signal~\cite{wolpaw2002brain,chaudhary2016brain}.
In a BCI speller based on code-modulated visual evoked potentials (c-VEPs), users select a target by looking at it, and each target changes brightness according to a distinct sequence called a stimulus code.
The decoder identifies the attended target by comparing the recorded electroencephalography (EEG) with the expected response to each candidate code~\cite{sutter1992brain,bin2009vep}.
Spellers using circularly shifted m-sequences, Gold codes, or random stimulation patterns have achieved high communication rates in non-invasive BCI experiments~\cite{bin2011high,thielen2015broad,thielen2021full,nagel2019world}.
c-VEP spelling has also been demonstrated in people with amyotrophic lateral sclerosis~\cite{verbaarschot2021visual}.

Many c-VEP decoders rely on calibration trials to estimate a user's EEG response to each stimulus code.
These trials can also be used to learn a spatial filter that combines the EEG channels before template matching~\cite{bin2011high,wittevrongel2017code}.
Because an averaged template is specific to the stimulus that evoked it, changing the code book can require new calibration.
New calibration may therefore be needed when stimulus parameters change or when non-binary m-sequences or sparse burst codes are introduced~\cite{wei2016stimulus,martinez2023non,castillos2023burst}.
Riemannian transfer and stimulus encoding models that draw on data from other users have reduced calibration in c-VEP systems~\cite{ying2022riemannian,miao2024high}.

Reconvolution builds a template from the timing of stimulus events~\cite{thielen2015broad}.
For each candidate code, it places a short response at each event and sums the responses, including where they overlap.
A separate spatial filter combines the recorded EEG channels into a single waveform for comparison with these templates.
The same principle of adding responses to overlapping events underlies visual impulse response estimation, temporal response functions, and regression-based event-related potential analysis~\cite{sutter2001imaging,lalor2006vespa,crosse2016multivariate,smith2015regression,ehinger2019unfold}.
A fitted temporal response can therefore generate a template for a code that was absent from training, provided the
estimated response remains suitable for that code.

Previous work has generated reconvolution templates for codes withheld from training and decoded new users by fitting a model to their unlabeled trials~\cite{thielen2015broad,thielen2021full,thielen2024exploring}.
The latter approach uses EEG from the target user during decoding without requiring labeled calibration trials.
Other studies have examined cross-user decoding of burst c-VEPs with participant-specific alignment or used a pretrained EEG foundation model for calibration-free decoding~\cite{velut2026neurophysiological,behboodi2025leveraging}.
Related encoding models have predicted responses to arbitrary stimulation patterns using models trained separately for each user~\cite{nagel2018modelling}.
These studies motivate separating the transfer of the spatial filter from that of the temporal response when both the user and the stimulus code family can change.

In this study, the spatial filter and temporal response were evaluated separately to determine which parameters require estimation from target-user data and which can be transferred from other users and code families.
Transfer was tested to new users, to codes held out of training within a code family, and between two code families with different temporal structure, m-sequence, and burst codes.
Estimates of each parameter from the target user and from other users were then compared at equal amounts of training data, so that the value of the user's own data was not confounded with the amount of data.
The training codes can also limit temporal-response transfer.
When every flash in a code book has the same duration, each offset follows its onset after a fixed delay.
A change to the onset response can then be canceled by a change to the offset response, and the predicted training waveform does not change.
The training data therefore cannot separate the two responses, although this separation matters when the response is applied to codes with other flash durations.
This ambiguity follows from the collinearity of event regressors~\cite{smith2015regression,ehinger2019unfold,dale1999optimal}, and its extent can be computed from the code book before any EEG is recorded.
Simulations and recorded EEG were used to test whether this ambiguity explains the accuracy lost when a model trained on burst codes decodes m-sequence codes.
The fixed transferred model was compared with unsupervised adaptation to the new user.
A hybrid decoder in which adaptation was initialized with the transferred model was also evaluated.
Transfer between two recording setups with different electrode montages and presentation rates was then tested.

\section{Methods}

\subsection{Datasets}

Three public c-VEP datasets were analyzed (table~\ref{tab:datasets}).
All were obtained through the Mother of All BCI Benchmarks (MOABB)~\cite{jayaram2018moabb,chevallier2024largest}.
The Thielen 2021 dataset~\cite{thielen2021full} comprises 30 participants who viewed 20 modulated Gold codes~\cite{gold1967optimal} presented at 60\,Hz and recorded with eight electrodes.
A trial lasted 31.5\,s, which is 15 cycles of a 126-bit code, and one cycle lasted 2.1\,s.
The Cabrera Castillos 2023 dataset~\cite{castillos2023burst} comprises 12 participants who each viewed m-sequence codes and burst codes at 100\% and
40\% stimulus amplitude, with four targets, 60 trials per condition, and 32 electrodes.
Each trial presented 132 frames of one code and lasted 2.2\,s. Code family and amplitude are the only stimulus factors that change between the four conditions of
this dataset.
Unless stated otherwise, the 100\% amplitude conditions were used.
The Thielen 2015 dataset~\cite{thielen2015broad} (12 participants, 108 trials each, 64 electrodes, 36 presented codes at 120\,Hz) was used only to test transfer between recording setups.
This study used previously published, publicly available EEG datasets collected in accordance with the ethical approvals and informed consent procedures described in the original publications. No new human participant data were collected.

\subsection{Synchronization and preprocessing}
\label{sec:prep}

Latencies were measured from the trial-onset markers distributed with each dataset.
In Thielen 2021, an optosensor wrote a synchronization signal into the EEG, and the original authors corrected stimulus onsets for the display raster latency~\cite{thielen2021full}.
That correction was not applied here.
In Thielen 2015, timing was verified with a light sensor to within 2\,ms~\cite{thielen2015broad}.
In Cabrera Castillos 2023, the EEG and the software markers were synchronized with Lab Streaming Layer, and no photodiode measurement of the display delay is reported.
Across datasets, latency estimates may include a delay between the recorded trigger and the actual change in display luminance.
The size and variability of that delay could not be determined from the available markers alone.

Each continuous recording was band-pass filtered at 2--30\, Hz with a fourth-order Butterworth filter in second-order sections, applied forward and backward, then resampled to 120\, Hz and cut into trials at the marker sample.
Zero-phase filtering uses future samples and was therefore applied offline.
Section~\ref{sec:controls} describes a control analysis with a causal filter.
The EEG reference of each dataset was kept as distributed.
Accuracy was the proportion of trials for which the highest-scoring candidate code matched the attended code.
For Thielen 2015, the decoder ranked 65 candidates, of which 36 were presented.
Every target belonged to the 36 presented codes, and $1/36=0.028$ was used as the chance level for the cross-setup analysis.

\begin{table}[tbp]
\centering
\caption{Public c-VEP datasets analyzed in this study and their recording and stimulation parameters.}
\label{tab:datasets}
\footnotesize
\setlength{\tabcolsep}{4pt}
\begin{tabular}{@{}lccccccc@{}}
\toprule
Dataset & Users & Channels & Codes & Presentation rate & Trial & \makecell{Trials\\ per user} & \makecell{Chance\\ level} \\
\midrule
Thielen 2021 & 30 & 8 & 20 Gold & 60\,Hz & 31.5\,s & 100 & 0.05 \\
Cabrera Castillos 2023 & 12 & 32 & \makecell{4 m-seq,\\ 4 burst} & 60\,Hz & 2.2\,s & \makecell{60 per\\ condition} & 0.25 \\
Thielen 2015 & 12 & 64 & 36 of 65 Gold & 120\,Hz & 4.2\,s & 108 & 0.028 \\
\bottomrule
\end{tabular}
\end{table}

\subsection{Reconvolution model and decoder}
\label{sec:model}

\begin{figure}[tbp]
\centering
\resizebox{\textwidth}{!}{\begin{tikzpicture}[x=1.1cm,y=1.2cm,font=\normalsize\sffamily]
  \definecolor{cblue}{HTML}{1B75BC}
  \definecolor{corange}{HTML}{D95F0E}
  \node[anchor=east] at (-0.2,4.25) {code $k$};
  \draw[thick] (0,4.0) -- (0.0,4.0) -- (0.0,4.5) -- (0.64,4.5) -- (0.64,4.0) -- (0.96,4.0) -- (0.96,4.5) -- (1.28,4.5) -- (1.28,4.0) -- (2.24,4.0) -- (2.24,4.5) -- (3.2,4.5) -- (3.2,4.0) -- (3.52,4.0) -- (3.52,4.5) -- (3.84,4.5) -- (3.84,4.0) -- (4.48,4.0) -- (4.48,4.5) -- (4.8,4.5) -- (4.8,4.0) -- (5.12,4.0);
  \foreach \x in {0.0,0.96,2.24,3.52,4.48} {\draw[thick,cblue] (\x,3.1) -- (\x,3.5);}
  \foreach \x in {0.64,1.28,3.2,3.84,4.8} {\draw[thick,corange] (\x,2.5) -- (\x,2.9);}
  \draw[thick,black!60] (0,1.9) -- (0,2.3);
  \node[anchor=east] at (-0.2,3.3) {onsets};
  \node[anchor=east] at (-0.2,2.7) {offsets};
  \node[anchor=east] at (-0.2,2.1) {trial start};
  \draw[black!40] (0,3.1) -- (5.12,3.1); \draw[black!40] (0,2.5) -- (5.12,2.5); \draw[black!40] (0,1.9) -- (5.12,1.9);
  \begin{scope}[shift={(6.0,1.8)}]
    \node[anchor=south] at (0.95,1.75) {temporal response $r$};
    \draw[black!40] (0,1.3) -- (1.8,1.3); \draw[black!40] (0,0.7) -- (1.8,0.7); \draw[black!40] (0,0.1) -- (1.8,0.1);
    \draw[thick,cblue,domain=0:1.8,samples=60] plot (\x,{1.3+0.45*exp(-((\x-1.15)^2)/0.012)-0.18*exp(-((\x-1.45)^2)/0.01)});
    \draw[thick,corange,domain=0:1.8,samples=60] plot (\x,{0.7+0.2*exp(-((\x-0.95)^2)/0.01)-0.15*exp(-((\x-1.45)^2)/0.012)});
    \draw[thick,black!60,domain=0:1.8,samples=60] plot (\x,{0.1+0.15*exp(-((\x-0.7)^2)/0.03)});
    \draw[->] (0,-0.15) -- (1.9,-0.15) node[right] {0.3\,s};
  \end{scope}
  \node at (5.55,2.7) {$\ast$};
  \draw[->,thick] (8.0,2.7) -- (8.6,2.7);
  \node[anchor=south] at (10.6,3.35) {template $s_k=M_k r$};
  \draw[black!40] (8.7,2.7) -- (12.1,2.7);
  \draw[thick,black,domain=8.7:12.1,samples=200] plot (\x,{2.7
    +0.35*exp(-((\x-9.3)^2)/0.004)+0.35*exp(-((\x-9.9)^2)/0.004)+0.35*exp(-((\x-10.6)^2)/0.004)
    +0.35*exp(-((\x-11.3)^2)/0.004)+0.35*exp(-((\x-11.85)^2)/0.004)
    -0.15*exp(-((\x-9.5)^2)/0.004)-0.15*exp(-((\x-10.1)^2)/0.004)-0.15*exp(-((\x-11.0)^2)/0.004)});
  \node[anchor=east] at (-0.2,0.6) {EEG $X$};
  \foreach \c/\ph in {0/0.0,1/1.3,2/2.1} {
    \draw[black!70,domain=0:5.12,samples=120] plot (\x,{0.2+0.4*\c+0.09*sin(deg(9*\x+\ph))+0.06*sin(deg(23*\x+2*\ph))});
  }
  \draw[->,thick] (5.4,0.6) -- (6.4,0.6) node[midway,above] {$w$};
  \draw[black!40] (6.6,0.6) -- (8.2,0.6);
  \draw[thick,black,domain=6.6:8.2,samples=120] plot (\x,{0.6+0.12*sin(deg(11*\x))+0.05*sin(deg(29*\x))});
  \node[anchor=north] at (7.4,0.35) {$Xw$};
  \draw[->,thick] (8.35,0.6) -- (8.95,0.6);
  \draw[->,thick] (11.2,2.2) -- (11.2,1.0);
  \node[draw,rounded corners,align=center,inner sep=4pt,anchor=west] at (9.0,0.6) {$\hat k=\arg\max_k \operatorname{corr}(Xw,s_k)$};
\end{tikzpicture}}
\caption{The reconvolution model. Luminance onsets (blue), offsets (orange), and the trial start (gray) are convolved
with their 0.3\,s responses, which together form the temporal response $r$, to give a template for each code. The
spatial filter $w$ projects the EEG onto one component, and the trial is assigned to the best-correlating template.
The traces are schematic.}
\label{fig:schematic}
\end{figure}
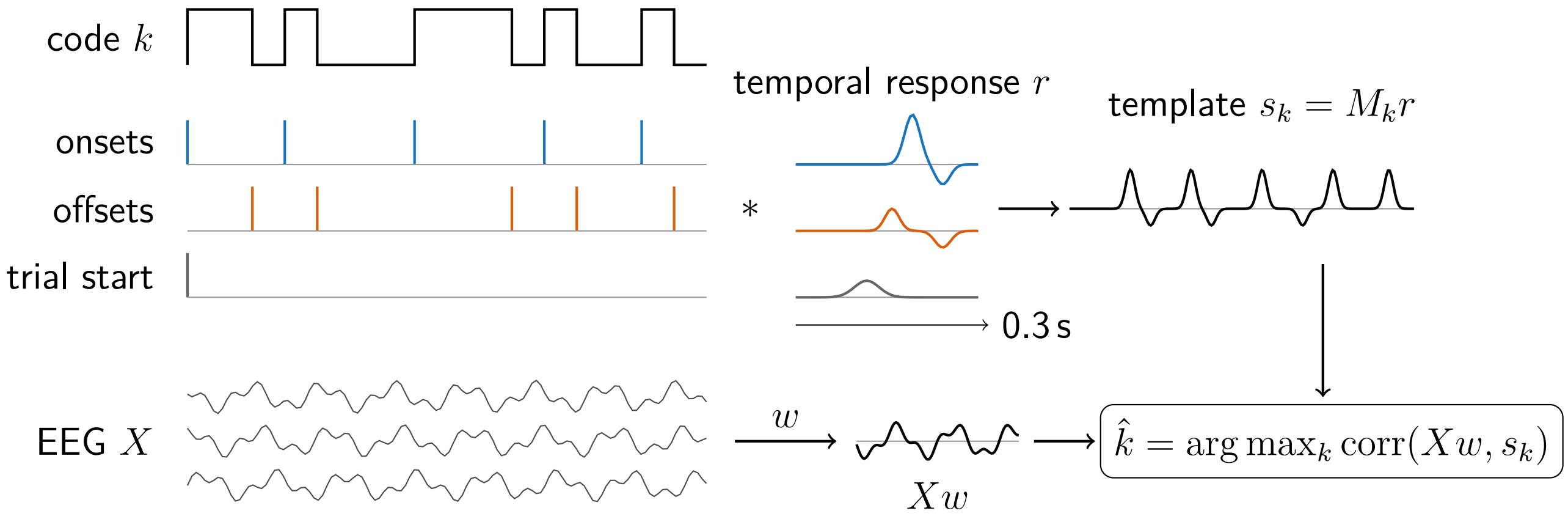

Let $X\in\mathbb{R}^{T\times C}$ be a trial of $T$ samples and $C$ channels.
Code $k$ is described by three event types: luminance onsets (dark to light), luminance offsets (light to dark), and the start of the trial.
For each event type $e$ and lag $\ell=0,\dots,L-1$, the structure matrix $M_k\in\{0,1\}^{T\times 3L}$ holds a one in row $t$ and column $(e,\ell)$ when an event of type $e$ occurs at sample $t-\ell$.
The response length was 0.3\,s ($L=36$ samples at 120\,Hz), so the temporal response $r\in\mathbb{R}^{3L}$ has 108 coefficients.
The model predicts the spatially filtered EEG of a trial of code $k$ as:
\begin{equation}
X w \;\approx\; M_k\, r
\label{eq:model}
\end{equation}
Thus the template $s_k=M_k r$ is the event sequence of the code convolved with the response to each event type (figure~\ref{fig:schematic}). Given training trials with known codes, the spatial filter $w\in\mathbb{R}^{C}$ and the
response $r$ were estimated jointly by CCA between the concatenated trials and their structure
matrices~\cite{thielen2015broad,thielen2021full}. Both covariances were computed once over the concatenated training data and shrunk as follows:
\begin{equation}
\hat\Sigma \;=\; (1-\gamma)\,\Sigma + \gamma\,\frac{\operatorname{tr}\Sigma}{q}\,I
\label{eq:shrink}
\end{equation}
With $q=C$ for the EEG covariance, $q=3L$ for the covariance of the structure matrix, and $\gamma=0.1$. A trial was
assigned to the code whose template correlated best with the filtered EEG:
\begin{equation}
\hat k \;=\; \arg\max_k\; \operatorname{corr}\!\left(Xw,\; M_k r\right)
\label{eq:decode}
\end{equation}
A different code book was decoded by building its structure matrices and keeping $w$ and $r$ unchanged. Because $w$ and
$r$ are estimated jointly, exchanging them between fits measures the contribution to decoding under the chosen model and estimator.
It does not measure a physiological difference.

\subsection{Transfer conditions and source pools}
\label{sec:conditions}

Transfer conditions were defined by the training data (table~\ref{tab:regimes}).
In the within-subject condition, the model was fitted on the target user's own trials of the decoded code family.
This condition gives the calibrated reference, estimated by leave-one-run-out cross-validation on Thielen 2021 and by stratified five-fold cross-validation on Cabrera Castillos 2023.
In the cross-subject condition, the model was fitted on pooled trials of other users with the same code family.
In the cross-code condition, it was fitted on the target user's own trials of one code family and decoded that user's trials of the other family.
In the cross-subject cross-code condition, it was fitted on other users' trials of one family and decoded the target user's trials of the other family.
A decoder fitted only to labeled trials from other users recorded on the same setup is considered the \emph{transferred model}.
The transferred model uses no labeled or unlabeled trials from the target user to fit or adapt its parameters.
The unsupervised and hybrid decoders use target-user EEG during decoding and are evaluated separately (section~\ref{sec:unsup_methods}).
Direction is written with an arrow, so that m-sequence~$\to$~burst means a fit on m-sequence trials that decodes burst trials. In every transfer condition the labels of the decoded trials were used only for scoring.

For held-out codes, the Thielen 2021 model was fitted on other users' trials of $K$ training codes and scored on the
target user's trials of the remaining $20-K$ codes. The decision was taken over all 20 codes, so chance remained 0.05.
The analysis used $K=10$ (primary), $K=5$, and $K=2$, each with 50 random code splits that were the same for every
target user. Two fits on all 20 codes served as references: the cross-subject model fitted on all source trials, and a size-matched control fitted on the same number of source trials as the held-out-code fit.

On Cabrera Castillos 2023, all 11 other users formed the source pool.
On Thielen 2021, to limit computation, the source pool of each target user was the first 12 entries of one seeded permutation of the other 29 users, and the same
permutation served every target user.
This pool, called the analysis pool, was fixed before the decoder was first run and was used for all subsequent analysis in Thielen 2021.
Because one permutation is a single random draw, the main estimate of cross-subject accuracy is the mean over five further, independently drawn 12-user pools, and the accuracy of the analysis pool is reported alongside it.

\subsection{Response substitution}
\label{sec:substitution}

This analysis tested whether the fitted temporal response is needed for decoding.
The fitted spatial filter and the true code book were kept, and $r$ was replaced by substitute kernels in the cross-subject cross-code and cross-code
conditions of Cabrera Castillos 2023.
The substitute kernels were defined in advance for each event type: an impulse at lag 0, an impulse at the lag of the fitted peak, a boxcar over the whole 0--300\, ms window, a boxcar over the main lobe of the fitted response (the run of coefficients around the peak that share its sign), and transformed versions of the fitted response.
For each event type, a substitute kernel took the sign and gain of the least-squares projection of the fitted response onto the kernel shape.
For the 0--300\, ms boxcar, this is the mean fitted coefficient.
Retention was defined as $\rho=(\bar a-0.25)/(\bar a_0-0.25)$, where $\bar a$ is the mean accuracy with the substitute kernel and $\bar a_0$ the mean accuracy with the fitted response.
The analysis plan fixed one primary comparison, the 0--300\, ms boxcar from m-sequence to burst codes in a new user, and defined a kernel with $\rho<0.5$ as failing to retain decoding.
The variability of the fit was estimated by refitting the model on 20 bootstrap resamples of the source users (in the cross-code condition, of the user's own trials) and taking the standard deviation of the group-mean accuracy.
Follow-up analysis shifted each kernel in time and compared energy-matched kernels from which the latency, the polarity, the width, or the waveform of the fitted response had been removed one at a time.

For both code families, latency was defined as the time of the positive peak in the fitted flash response. The flash response was obtained by adding the onset response to the offset response delayed by four frames (66.7\, ms).
The peak was located between samples by three-point parabolic interpolation.
For burst codes, the latency was compared with a flash-locked average at Oz, and it was recomputed with zero-phase preprocessing variants.

\subsection{Own and population parameters at matched training size}
\label{sec:factorial}

Two estimates of each decoder parameter were crossed, one from the target user's labeled trials and one from an equal number of labeled trials drawn across source users.
The target-user training and test trials came from the same session.
All four combinations of spatial filter and temporal response were evaluated on the same test trials.
The main effect of each parameter was the accuracy difference between its individual and population estimates, averaged over the two estimates of the other parameter.
The interaction measured how the advantage of an individual estimate changed when the other parameter was also estimated from the target user.

The comparison was run in three designs with six settings in total.
Across code families on Cabrera Castillos 2023, the models were fitted on one family with 11 to 132\,s of training data and decoded the other family, in both directions.
Within a code book on Cabrera Castillos 2023, the models were fitted and tested on the same family (m-sequence or burst)
with 2.2 to 105.6\,s of training data.
Within the code book on Thielen 2021, the models used 2.1 to 2520\,s of training
data and were scored at 2.1\,s windows (one code cycle) and at 31.5\,s windows. Within a code book, the test trials were the held-out folds of the within-subject cross-validation, and the user's own training trials were drawn from the remaining folds.
At every training size, accuracy was averaged over repeated random draws of the training trials.
The effects were computed at every training size, with Holm correction over effects and sizes within each of the six settings. 
Two further comparisons were made.
The first, at the largest training size, compared the model built from both of the user's own estimates with a model that combined the user's own filter with the population response estimated from the whole source pool.
The second, at every training size, compared calibration routes that refit the whole model, only the spatial filter, or the spatial filter together with one gain per event type.
In two controls of the first comparison, the population response was replaced by the response of a single other user and, post hoc, by the mean of the source users' own responses.

\subsection{Identifiability of event responses}
\label{sec:ident_methods}

Let $M$ be the matrix formed by stacking the structure matrices of all codes of a code book one below the other, and let $m_{e,\ell}$ denote its column for event type $e$ at lag $\ell$.
Suppose that every flash that starts inside the analyzed window lasts $d$ samples, where a flash may run past the end of the window.
Each offset in the window then occurs exactly $d$ samples after an onset, so that:
\begin{equation}
m_{\mathrm{off},\ell} \;=\; m_{\mathrm{on},\ell+d} \qquad \ell=0,\dots,L-1-d
\label{eq:collinear}
\end{equation}
The null space of $M$ therefore contains the subspace $\mathcal{N}$ of dimension $\max(0,L-d)$ spanned by the vectors
$u_{\mathrm{on},\ell+d}-u_{\mathrm{off},\ell}$ for $\ell=0,\dots,L-1-d$, where $u_{e,\ell}$ is the unit vector in $\mathbb{R}^{3L}$ that selects the coefficient of event type $e$ at lag $\ell$.
Any two responses $r$ and $r+\nu$ with $\nu\in\mathcal{N}$ generate identical training templates.
The combined flash response $f(t)=r_{\mathrm{on}}(t)+r_{\mathrm{off}}(t-d)$ is invariant to these changes.
When $d<L$, the collinearity establishes at least $L-d$ undetermined directions under the stated event and window conditions.
Additional dependencies may arise from the rest of the design matrix, so the full null-space dimension was evaluated separately for each tested code book.
A flash cut at the start of the window or a departure from the fixed-duration onset--offset relation can remove the
corresponding exact column dependencies.
Because shrinkage acts as a ridge penalty on $r$, the fitted response has no component in $\mathcal{N}$; among equivalent divisions, it has the smallest norm.

The rank of $M$ was computed at tolerances from $10^{-14}$ to 0.1, and its singular values were computed for the original code books and for variants of them.
A pre-specified test, the null-space replacement, then replaced only the undetermined component of the burst response with that of the
m-sequence response fitted on the same source users, $r_{\mathrm{fill}}=r_b+\alpha\,P_{\mathcal{N}} r_m$, where $P_{\mathcal{N}}$ projects onto $\mathcal{N}$.
The scalar $\alpha$ puts the two fits on a common scale and sign: it was set by least squares so that the burst templates of $\alpha r_m$ matched those of $r_b$.
The gain in burst~$\to$~m-sequence accuracy was compared with a recovery threshold of 0.033, twice the fit variability.
This test borrows m-sequence data, so it is a diagnostic and not a correction.
A converse replacement took the determined component from the m-sequence response and kept the undetermined component of the burst response.
Both replacements were repeated at 40\% amplitude.
A post hoc control replaced the undetermined component with random null-space directions of equal norm.
Follow-up analysis constrained the burst fit without m-sequence data.

Two simulations complemented this test.
In the first, each simulated user was built from one recorded user.
The m-sequence response fitted to that user served as the true response for both code families.
It was convolved with the real code books and added to phase-randomized surrogates of the residual noise of the same user.
Variants of this simulation added adaptation or saturation. In the second simulation, a known kernel was recovered from hypothetical code books, and the recovery error was related to the singular values of their structure matrices.

\subsection{Unsupervised decoder and hybrid decoder}
\label{sec:unsup_methods}

The transferred model was compared with an unsupervised decoder, cumulative unsupervised reconvolution CCA in the
manner of Thielen \textit{et al.}~\cite{thielen2021full,thielen2024exploring}. The trials of each target user were presented in 10 random orders, which were
the same for every method. To decide the trial at position $i$, the unsupervised decoder fitted the CCA to trials 1 to $i-1$ with
their decoded labels, together with trial $i$ assigned to each candidate code in turn. It chose the candidate with the
largest canonical correlation on trial $i$. The current trial thus enters the fit that decodes it, which is also possible in online use.
Later trials do not enter this fit, and trial $i$ joined the history with its decoded label only after its decision.
The hybrid decoder used the same rule, with the CCA statistics of the transferred model added as a prior worth
$\kappa=10$ trials, a value fixed in advance. Target labels were used only to score the decisions.

The primary endpoint was the accuracy over the first 10 trials in three settings: Thielen 2021 at 31.5\,s and both cross-subject cross-code directions of Cabrera Castillos 2023, with Holm correction over the three.
The pre-specified comparison used an untuned unsupervised decoder with the channels, shrinkage and event model of the transferred model.
After its results were known, a second, tuned unsupervised decoder was designed.
For each target user, the tuned decoder was configured on the source users only.
Its channel set, shrinkage, event model, and response window were set to the configuration with the highest mean accuracy over the first 10 trials of those source users.
For the tuned unsupervised decoder, windows of 4.2 and 2.1\,s on Thielen 2021 were secondary settings, with Holm correction over the two.
Six pre-specified tests used the hybrid in the configuration of the untuned unsupervised decoder. In each of the three settings, the
hybrid was compared with that decoder over the first 10 trials and with the transferred model over whole sessions, with Holm correction over the six.
The tuned configuration of the hybrid was chosen post hoc, and the same six tests were repeated for it against the tuned unsupervised decoder and the transferred model, with Holm correction over the six.
In an additional test, the first three decoded labels of each sequence were forced to be wrong, and accuracy was compared with a reference in which they were forced to be correct.
The computation time of each update was also measured.

\subsection{Decoding time, information transfer rate, and stopping}
\label{sec:itr_methods}

Models fitted on full trials were scored on test trials truncated to windows of 1 to 31.5\,s (Thielen 2021) and 0.55 to 2.2\,s (Cabrera Castillos 2023). The information transfer rate (ITR) followed Wolpaw~\cite{wolpaw1998eeg,wolpaw2002brain}:
\begin{equation}
B = \log_2 N + P\log_2 P + (1-P)\log_2\frac{1-P}{N-1}\qquad \mathrm{ITR}=\frac{60\,B}{\tau+o}
\end{equation}
with $N$ codes, accuracy $P$, window $\tau$, and an assumed selection overhead $o$, and with $B$ set to 0 for $P\le 1/N$.
With $o=0$, the ITR is a theoretical rate that counts only the decoding window~\cite{yuan2013study}.
Because $B$ is convex in $P$, the mean of the per-user ITRs is at least the ITR of the mean accuracy.
The analysis plan named the per-user mean as primary, and both values are reported.
Dynamic stopping~\cite{schreuder2013optimizing,ahmadi2024bayesian} used a margin rule with a target accuracy of 0.95, calibrated on the source users only.
All rates were computed from replayed recorded trials, and no online BCI was run.

\subsection{Recording setups and control analyses}
\label{sec:controls}

Transfer between recording setups was tested with Thielen 2015 and Thielen 2021. A model fitted on all 12 users of
Thielen 2015 decoded the users of Thielen 2021, and a model fitted on the first 12 users of Thielen 2021 decoded the users of Thielen 2015.
Both directions used only the eight channels that the two datasets share (Fpz, T7, T8, POz, O1, Oz, O2, and Iz, as labeled in the dataset files, the Thielen 2021 article~\cite{thielen2021full} lists Fz in place of Fpz).
As a diagnostic that uses target labels, the spatial filter and the temporal response were exchanged between the source fit and a fit on the target data.
Further analyses aligned the source model to the target data without labels.
Transfer was also tested between Cabrera Castillos 2023 and Thielen 2021, whose codes were both presented at 60\,Hz, on the three occipital channels that the two datasets share (O1, Oz, and O2).

Four control analyses were run. First, the shrinkage value was examined.
Without shrinkage, the CCA fit is ill-posed for burst codes, because the covariance of their structure matrix is
singular.
The value $\gamma=0.1$ was chosen after an initial inspection of these data and was used throughout,
including the analyses between setups. A sweep over $\gamma\in\{0, 0.01, 0.03, 0.1, 0.3, 0.6\}$ tested which conclusions depend on it.
Second, the zero-phase band-pass filter was replaced by the same filter run causally, forward only.
Four transfer accuracies and their calibrated references were recomputed: the Thielen 2021 cross-subject accuracy at 31.5\,s and at 2.1\,s windows, and the two cross-subject cross-code accuracies of Cabrera Castillos 2023.
A rule fixed before the runs counted a change as negligible if its mean lay within $\pm0.02$ and noted separately whether the whole 95\% interval also lay within this range.
Third, the transferred model was restricted to occipital channels (five of the eight channels on Thielen 2021, and eight occipito-parietal of the 32 channels on Cabrera Castillos 2023 from m-sequence to burst codes).
A pre-specified test examined whether these sets were non-inferior to the full montage at a margin of 0.05.
Fourth, in a post hoc analysis, the covariances of the users were aligned by Euclidean alignment~\cite{he2019transfer} before pooling.

\subsection{Statistical analysis}
\label{sec:stats}

The user was the unit of analysis. Summaries are means over users with 95\% confidence intervals (CIs) from a percentile bootstrap (5000
resamples, seed 0).
Paired comparisons used the two-sided Wilcoxon signed-rank test. The test was exact for $n\le13$,
and for $n=30$ it was exact unless ties or zero differences occurred, in which case the normal approximation was used.
With 12 users the smallest attainable $p$ is $4.9\times10^{-4}$.
Accuracies were compared with chance by signed-rank
tests on the difference between accuracy and chance, two-sided unless stated otherwise. Holm correction~\cite{holm1979simple} was applied within each analysis family.
Table~\ref{tab:claims_main} summarizes the main comparisons and the value against which each was tested.
At the Cabrera Castillos operating point (four codes, 2.2\,s, accuracy 0.844) an accuracy loss of 0.05 corresponds to a loss of 5.1\, bit/min in the theoretical ITR, and at the Thielen 2021 operating point (20 codes, 31.5\,s, accuracy 0.926) to 0.71\, bit/min.

\section{Results}

\subsection{Decoding of new users, held-out codes, and a second code family}
\label{sec:res_xsub}

\begin{figure}[tbp]
\centering
\includegraphics[width=\textwidth]{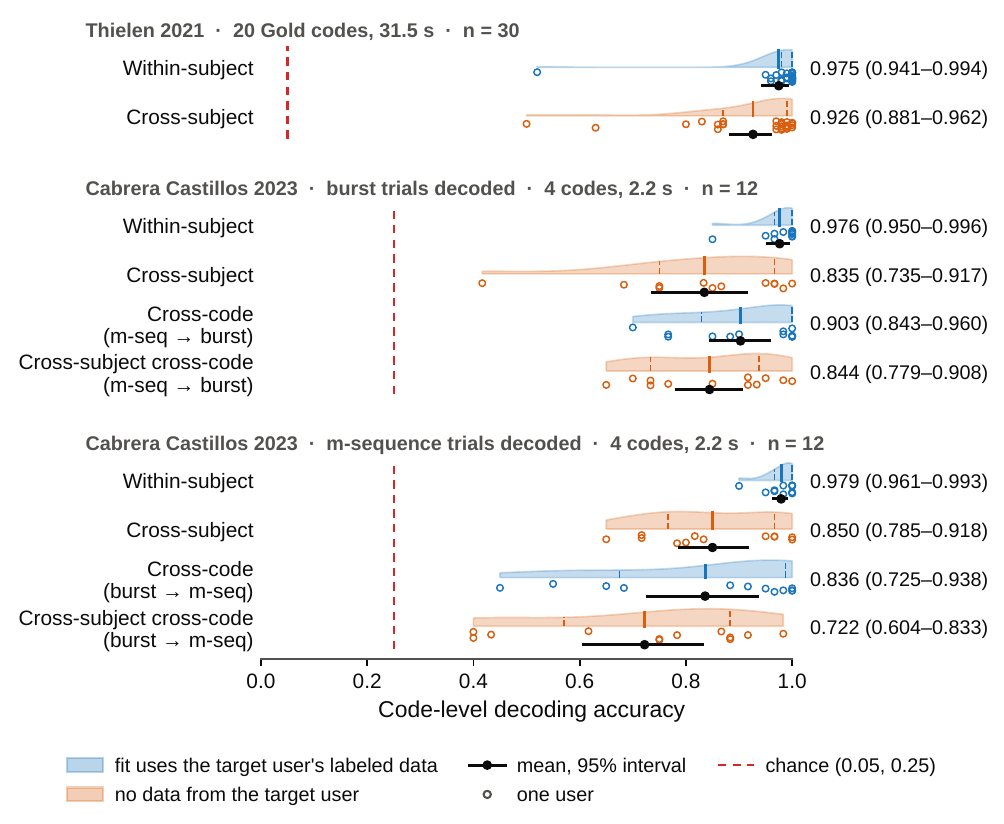}
\caption{Decoding accuracy by transfer condition. Half-violins show the accuracies of the users (solid line: mean;
dashed lines: quartiles), circles show individual users, and black markers show the mean with its 95\% bootstrap
interval. Blue: the fit used labeled data of the target user; orange: no data of the target user. Red dashed lines
mark chance.}
\label{fig:regimes}
\end{figure}

A model fitted on other users decoded new users well above chance (figure~\ref{fig:regimes},
table~\ref{tab:regimes}). In Thielen 2021, mean accuracy on 31.5\,s Gold-code trials was 0.910 across five random pools
of 12 source users (95\% CI 0.860--0.951, $n=30$, chance 0.05).
Accuracy across these five pools ranged from 0.889 to 0.923, while the calibrated within-subject decoder reached 0.975.
The fixed analysis pool yielded 0.926 (95\% CI 0.881--0.962), which was 0.016 higher than the mean across the five
random pools (95\% CI 0.003--0.036, $p=0.0046$).
Using all 29 eligible source users yielded 0.907.
The direction of the calibration and individual-response effects was unchanged when those comparisons were repeated
across seven source pools.

The model also decoded codes that it had not seen during training. Fitted on other users' trials of 10 training codes,
it decoded the 10 held-out codes at 0.924 (95\% CI 0.878--0.960; pre-specified primary comparison). The cross-subject model fitted on
all 20 codes reached 0.927 on the same trials. With the model fitted on the 10 training codes, the target user's trials of the training codes
were decoded 0.0020 better than the trials of the held-out codes (95\% CI 0.0006--0.0037). This difference was detectable but small relative to the pre-specified equivalence margin of $\pm0.05$.
This comparison concerns new codes within the same Gold-code family and modulation scheme.

\begin{table}[tbp]
\centering
\caption{Accuracy in every transfer condition (mean over users, 95\% bootstrap interval). Own: trials of the target
user; other: trials of the other users. Chance is 0.05 (Thielen 2021) and 0.25 (Cabrera Castillos 2023).}
\label{tab:regimes}
\footnotesize
\setlength{\tabcolsep}{3pt}
\begin{tabularx}{\textwidth}{@{}>{\raggedright\arraybackslash}X>{\raggedright\arraybackslash}p{0.15\textwidth}>{\raggedright\arraybackslash}p{0.12\textwidth}ccc@{}}
\toprule
Condition & Fitted on & Target data & Thielen 2021 & \multicolumn{2}{c}{Cabrera Castillos 2023} \\
\cmidrule(l){5-6}
 & & & & burst decoded & m-sequence decoded \\
\midrule
Within-subject & own, decoded family & labeled & \makecell{0.975\\(0.941--0.994)} & \makecell{0.976\\(0.950--0.996)} & \makecell{0.979\\(0.961--0.993)} \\
Cross-subject$^{a}$ & other, decoded family & none & \makecell{0.926\\(0.881--0.962)} & \makecell{0.835\\(0.735--0.917)} & \makecell{0.850\\(0.785--0.918)} \\
Cross-subject, mean over random pools & other, decoded family & none & \makecell{0.910\\(0.860--0.951)} & -- & -- \\
Cross-subject, held-out codes ($K=10$) & other, 10 other codes & none & \makecell{0.924\\(0.878--0.960)} & -- & -- \\
Cross-code & own, other family & labeled, other family & -- & \makecell{0.903\\(0.843--0.960)} & \makecell{0.836\\(0.725--0.938)} \\
Cross-subject cross-code & other, other family & none & -- & \makecell{0.844\\(0.779--0.908)} & \makecell{0.722\\(0.604--0.833)} \\
\bottomrule
\end{tabularx}

\smallskip
\raggedright\footnotesize $^{a}$On Thielen 2021 with the analysis pool of 12 source users; on Cabrera Castillos 2023 with
all 11 other users.
\end{table}

A model fitted on one code family decoded the other family in both directions on Cabrera Castillos 2023, which has
four candidate targets. A model fitted on a user's own trials of one family decoded that user's trials of the other family at 0.903
from m-sequence to burst codes and at 0.836 from burst to m-sequence codes. With no data from the target user, a model
fitted on other users' m-sequence trials decoded burst trials at 0.844, and a model fitted on other users' burst trials
decoded m-sequence trials at 0.722.

The change of code family had a cost in one direction. The cost of the change of code family was defined as the
accuracy of the cross-subject cross-code model minus the accuracy of the same-code reference, which is the
cross-subject model fitted on the same source users' trials of the decoded family.
From burst to m-sequence codes, accuracy was 0.128 below the same-code reference (0.850 in
table~\ref{tab:regimes}; 95\% CI of the difference $-0.206$ to $-0.054$; $p=0.0098$). From
m-sequence to burst codes, no cost was detected, with a difference of $+0.010$ (95\% CI $-0.035$ to $+0.063$); with 12 users, this comparison had 80\% power only for differences of 0.081 or more. Transfer to a new user was 0.122 more accurate from m-sequence to burst codes than in the reverse direction (95\% CI 0.039--0.221; $p=0.018$).

The two code families were characterized by differences in event density, flash duration, duty cycle, and correlation structure. 
The m-sequence codes are on for 0.489 of the frames, with 7.61 onsets per second when the code is counted as periodic, and their flashes last 2 to 14 frames.
The burst codes are on for 0.17 of the frames, with 2.61 onsets per second.
All burst flashes last exactly four frames, except the last flash of one code, which the end of the code cuts to two frames (0.0435 of the flashes).
With two families recorded on one setup, a comparison of families cannot separate these properties.
The identifiability analysis in section~\ref{sec:identifiability} addresses one of them, the flash duration.

\subsection{Own and population parameters at matched training size}
\label{sec:res_factorial}

The matched-size comparisons ask whether using the target user's data improves a decoder parameter when the number of available training trials is held constant.
The gains reported below are absolute differences in accuracy between the individual and population estimates.

\begin{figure}[tbp]
\centering
\includegraphics[width=\textwidth]{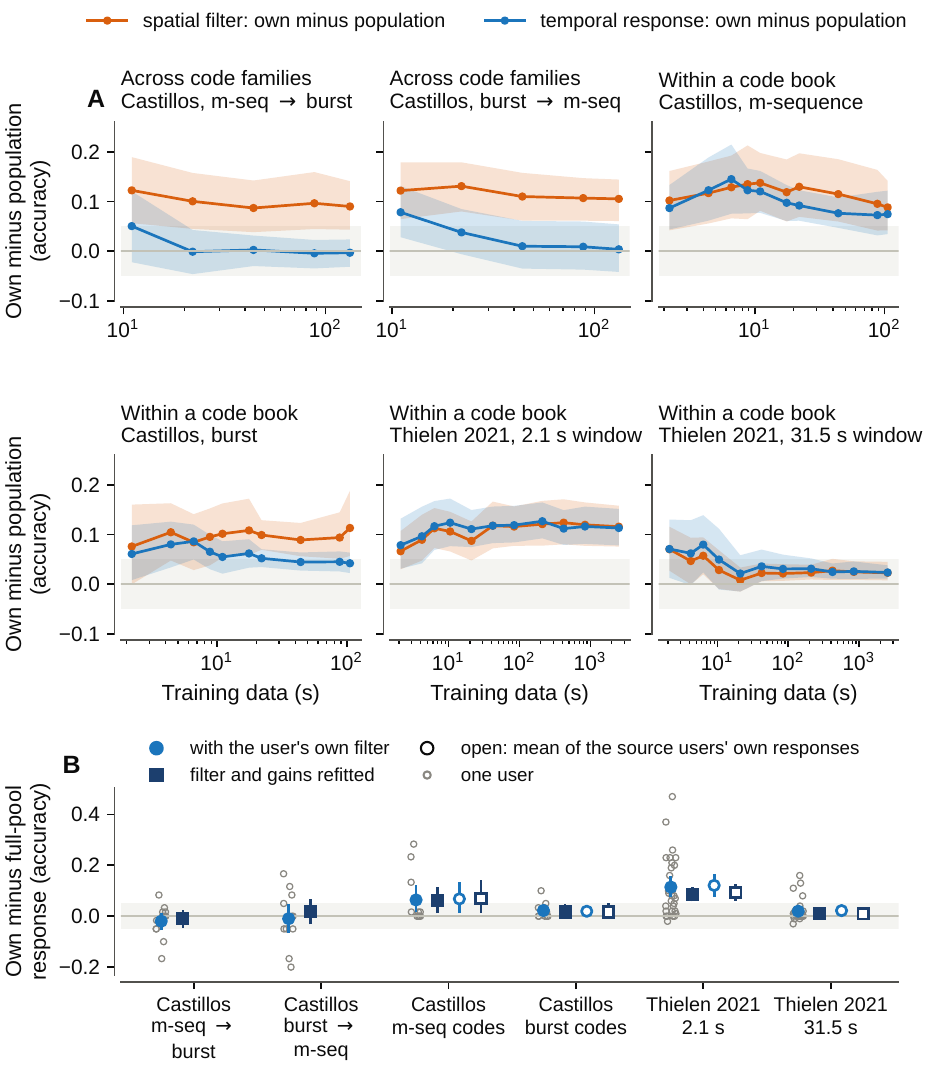}
\caption{Spatial filter and temporal response at matched training size. (A) Accuracy with the user's own minus the
population estimate, for the spatial filter (orange) and the temporal response (blue), with 95\% bootstrap bands.
(B) User's own response minus the whole-pool population response at the largest training size. Gray bands mark
$\pm0.05$.}
\label{fig:factorial}
\end{figure}

The user's own spatial filter improved accuracy in every setting, as shown in figure~\ref{fig:factorial}A.
At the largest training size, the user's own filter added 0.090 (95\% CI 0.043--0.141) from m-sequence to burst codes and 0.105 (0.061--0.144) from burst to m-sequence codes, 0.088 and 0.113 within the m-sequence and burst code books of Cabrera Castillos 2023, and 0.116 at 2.1\,s windows on Thielen 2021.
At the 31.5\,s window, where accuracy is near its ceiling, it added 0.023.
These effects were significant after Holm correction within each setting ($p\le0.037$).

Across code families, the user's own temporal response did not detectably improve on the population response once more than 11\,s of training data were available.
At 132\,s the differences were $-0.0033$ (90\% CI $-0.0276$ to $+0.0197$) from m-sequence to burst codes and $+0.0035$ (90\% CI $-0.0354$ to $+0.0451$) in the reverse direction.
Both intervals lie inside the margin of $\pm0.05$ fixed in the analysis plan.
With only 11\,s of data, the user's own response was better from
burst to m-sequence codes ($+0.078$, 95\% CI $+0.028$ to $+0.131$; $p=0.016$), but this effect did not remain significant after Holm correction over effects and sizes ($p=0.16$).

Within a code book, the user’s own temporal response improved decoding accuracy.
The gain was 0.074 for the m-sequence and 0.042 for the burst code book of Cabrera Castillos 2023, and 0.113 and 0.023 at the 2.1 and 31.5\,s windows of Thielen 2021.

This within-code-book advantage remained when the population response was estimated from the full source pool rather than a trial count matched to the user’s own response (figure~\ref{fig:factorial}B).
With the user's own filter in both models, the gain was 0.064 (95\% CI 0.015--0.122) for m-sequence codes, 0.022 (0.007--0.040; Holm-adjusted $p=0.063$) for burst codes and, 0.114 (0.074--0.158) at 2.1\,s on Thielen 2021.
Across code families, the differences were $-0.019$ and $-0.0097$, with 95\% intervals that reach $-0.056$ and $-0.067$, so this comparison is inconclusive at a margin of $\pm0.05$.
Other estimators of the population response did not remove the gain within a code book.
The response of a single other user, combined with the user's own filter, was worse than the model built from the user's own estimates, by 0.153 at 2.1\,s on Thielen 2021.

Calibration of the spatial filter alone, with the population response kept fixed, was more accurate than full calibration at the smallest training size.
At that size, however, it was less accurate than using no target data at all.
It also did not reach accuracies of 0.80, 0.90, or 0.95 detectably faster than full calibration that started from the transferred model.

\subsection{Substitution of the temporal response}
\label{sec:res_substitution}

\begin{figure}[tbp]
\centering
\includegraphics[width=\textwidth]{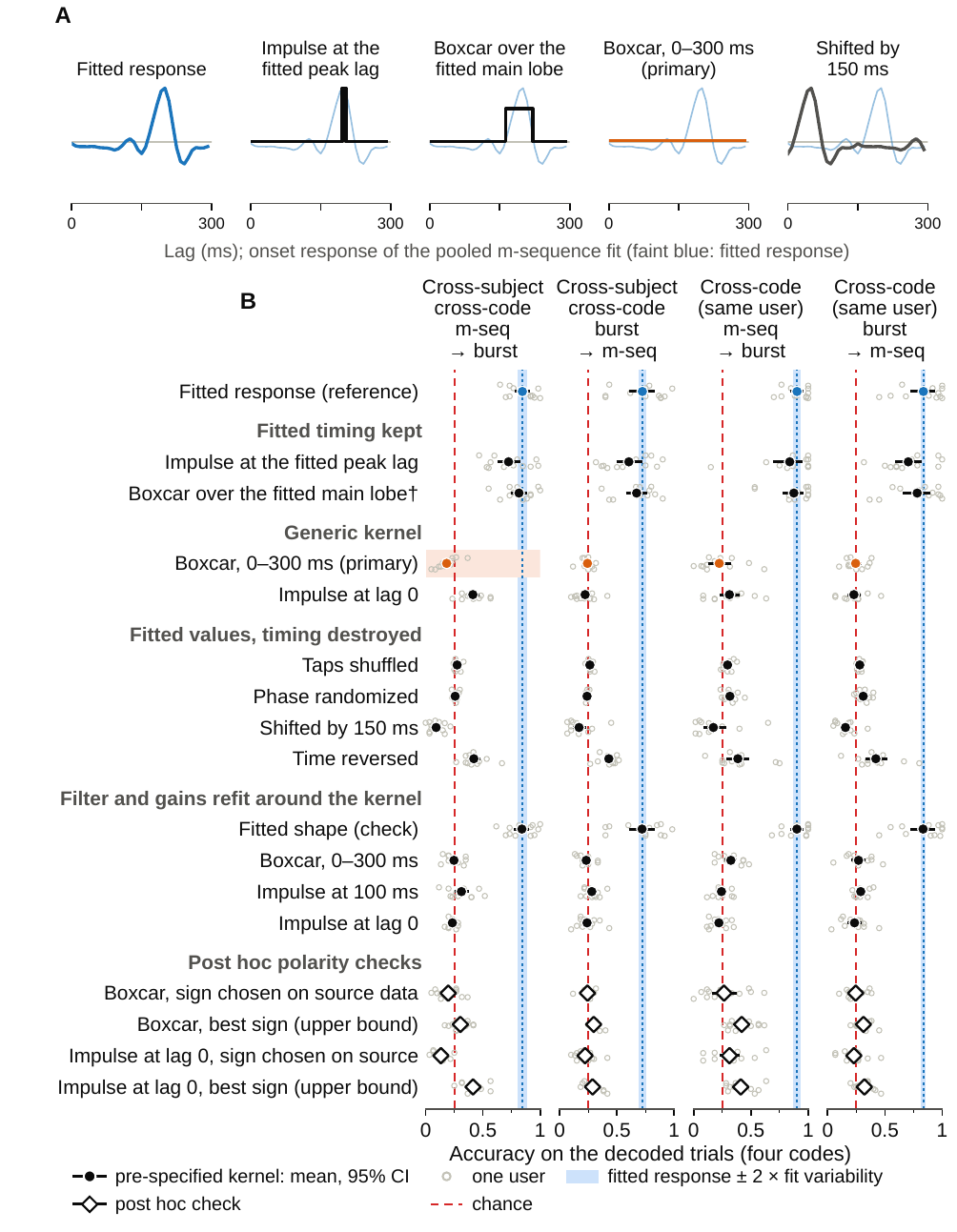}
\caption{Decoding after replacement of the fitted temporal response. (A) Substitute kernels for the onset response of
the pooled m-sequence fit (faint line: fitted response). (B) Accuracy with each kernel in the four transfer
conditions of Cabrera Castillos 2023 (mean and 95\% bootstrap interval; small circles: users). The blue band marks
the fitted response $\pm$ twice the fit variability, the red dashed line marks chance, and the shaded cell marks the
primary comparison. $^\dagger$Grouped with the timing-preserving kernels post hoc.}
\label{fig:kernels}
\end{figure}

A generic boxcar kernel could not replace the fitted temporal response, as shown in figure~\ref{fig:kernels}.
With a boxcar over the whole 0--300\, ms window in place of the fitted response, accuracy from m-sequence to burst codes in a new user fell from 0.844 to 0.183 (95\% CI 0.137--0.231).
The difference was $-0.661$ (95\% CI $-0.756$ to $-0.571$; $p=4.9\times10^{-4}$; pre-specified primary comparison).
The retention was $-0.112$, below the pre-specified criterion of 0.5.

Kernels that kept the fitted timing retained most of the accuracy.
A single impulse per event at the lag of the fitted peak reached 0.724 (retention 0.797, 95\% CI 0.696--0.883), and a boxcar confined to the fitted main lobe reached 0.815 (retention 0.951; this kernel was grouped with the timing-preserving kernels post hoc).
When the fitted response was shifted in time, its retention halved at shifts of 17 to 33\, ms.
A similar tolerance ($\pm25$ to $\pm33$\, ms) was found in the cross-subject condition without a change of code family, so it reflects template matching with these codes and is not specific to transfer.
Among energy-matched kernels, removing the fitted latency reduced accuracy by 0.416 and removing the relative polarity of the event responses reduced it by 0.349, whereas removing the waveform within the main lobe changed
accuracy by 0.0042 (95\% CI $-0.0181$ to $+0.0250$).
In the shift analysis, the lag fitted on other users and on the other code family gave the highest group accuracy, or lay within one sample of the lag that did.

The accuracy with the 0--300\, ms boxcar was below chance. The flat kernels produced similar templates for several codes, and the resulting pattern of decoding errors was consistent with those template similarities.
In 10 of 12 users, these templates predicted that the trials of all four codes would be assigned to the same two codes, and 0.557 of the
errors fell on the code predicted from the templates (chance 1/3).
Refitting the spatial filter and one gain per event type, with the boxcar kept as the response, did not restore decoding (0.247).

The latencies of the fitted response in the two code families lay within one 60\,Hz frame of each other.
The flash response, which is the onset response plus the offset response delayed by one four-frame flash, peaked at 199.2\, ms (95\% CI 193.0--205.8) for m-sequence codes and at 191.4\,ms (185.1--198.1) for burst codes. The difference between families was 7.7\,ms (95\% CI 3.1--11.9).
Its interval lay within one frame ($\pm16.7$\,ms) but not within one 120\,Hz sample ($\pm8.33$\,ms), and the difference depended on the estimator: it was 3.7\,ms (95\% CI $-2.5$ to $+9.2$) when the onset response was used for the m-sequence codes.
For burst codes, a flash-locked average at Oz peaked within 1 to 2\,ms of the fitted flash response, and zero-phase preprocessing variants moved the median per-user peak by at most 4.8\,ms.
The forward patterns~\cite{haufe2014interpretation} and the spatial filters had the same occipital-positive sign as the pooled fit in all 12 users of each family.

\subsection{Identifiability of onset and offset responses}
\label{sec:identifiability}

\begin{figure}[tbp]
\centering
\includegraphics[width=\textwidth]{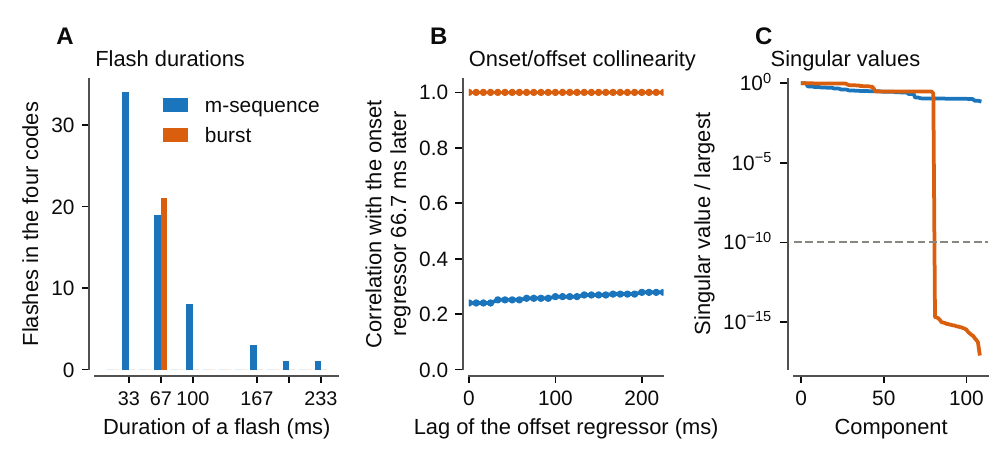}
\caption{Identifiability of onset and offset responses in the code books of Cabrera Castillos 2023 (blue: m-sequence;
orange: burst). (A) Durations of complete flashes. (B) Correlation of the offset regressor with the onset regressor
66.7\, ms later. (C) Relative singular values of the structure matrix.}
\label{fig:ident}
\end{figure}

The burst code book does not identify onset and offset responses separately, as shown in figure~\ref{fig:ident}.
Every complete flash of the four burst codes lasted four frames (66.7\,ms, or $d=8$ samples at 120\, Hz), whereas the m-sequence flashes lasted 2 to 14 frames (figure~\ref{fig:ident}A).
The burst offset regressors were therefore perfectly correlated with the onset regressors 66.7\,ms later (figure~\ref{fig:ident}B).
The burst structure matrix had rank 80 of 108, so its null space had dimension 28, equal to the lower bound $L-d$ implied by equation~(\ref{eq:collinear}) (figure~\ref{fig:ident}C).
The null space had this dimension at every tolerance from $10^{-14}$ to 0.1, with or without the trial-start regressor, and for any single code.
The m-sequence matrix had full rank, with a smallest relative singular value of 0.076.
When the burst codes were repeated two or three times within a trial, or when one flash was edited to another duration, the burst matrix reached full rank but remained weakly determined (smallest relative singular values 0.028 to 0.041). 
The fitted burst response had no component in the null space, as expected from the ridge penalty.

Full rank alone did not guarantee that the response could be recovered, as a post hoc simulation with a known kernel showed. 
The burst code book determines a 44-dimensional part of the 72 onset and offset coefficients, and this part was recovered with a relative error of 0.082 to 0.086 from every code book tested.
The error of the full kernel followed the smallest singular values.
It was 0.580 for the burst code book and 0.102 for the m-sequence code book, and it lay between these values for the modified burst code books: 0.450 with two repetitions (smallest relative singular value 0.028), 0.404 with one edited flash (0.036), and 0.243 with three edited flashes.
Directions with relative singular values below about 0.1 were recovered poorly, with or without noise.

\begin{figure}[tbp]
\centering
\includegraphics[width=\textwidth]{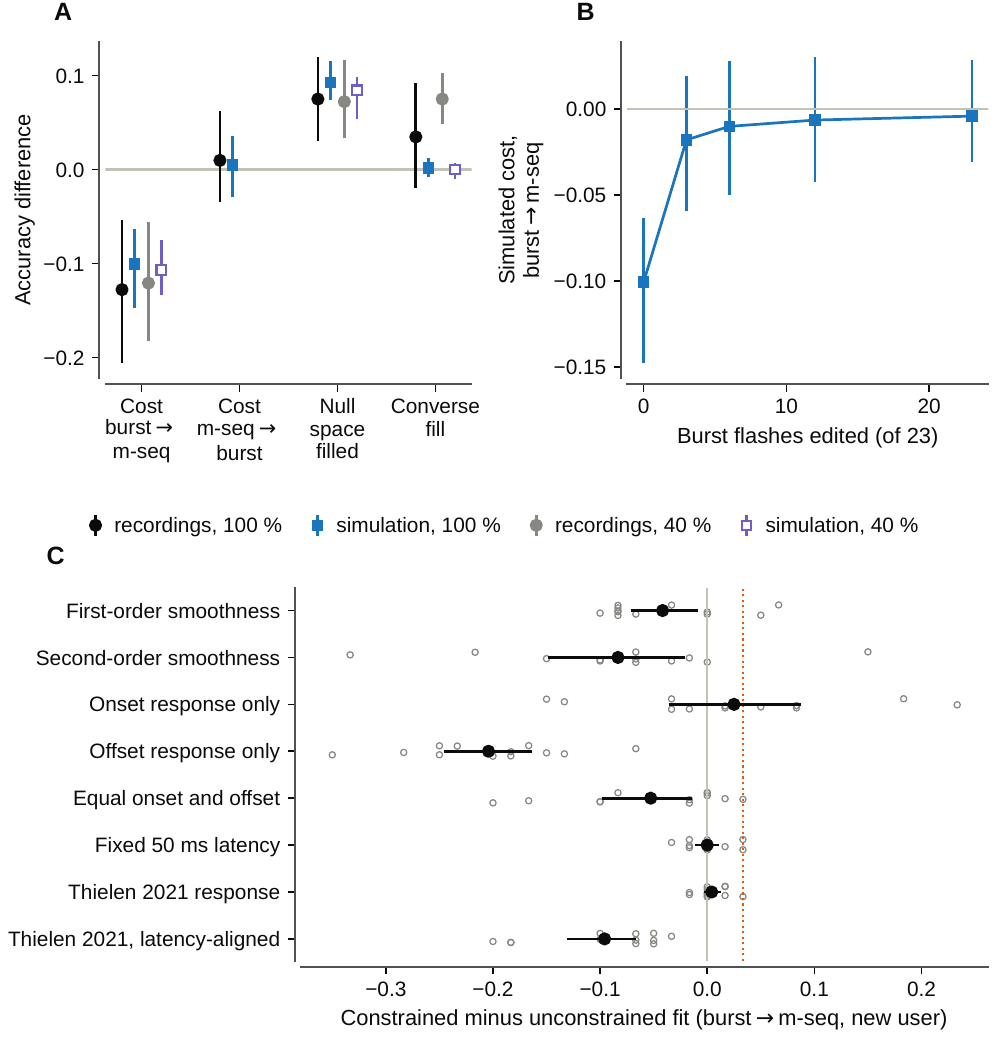}
\caption{Identifiability in the recordings and in simulation. (A) Costs of the change of code family and gains from the
null-space and converse replacements, in the recordings and in simulations with identical true responses in both
families. (B) Simulated burst~$\to$~m-sequence cost when burst flashes are edited to other durations. (C) Constraints
on the burst fit that use no m-sequence data, minus the unconstrained fit; the dotted line marks the recovery
threshold.}
\label{fig:sim}
\end{figure}

In simulation, the structure of the burst codes was sufficient to produce most of the observed cost (figure~\ref{fig:sim}A).
In simulated EEG in which both families share the same true responses, the burst~$\to$~m-sequence cost was $-0.101$ (central 95\% of 20 simulated cohorts $-0.148$ to $-0.063$), and the m-sequence~$\to$~burst cost was $+0.0050$.
The null-space replacement gained $+0.093$, and the converse replacement gained $+0.0019$. Over the first 10 cohorts the simulated cost was $-0.097$, which is 0.76 of the observed cost of $-0.128$; these cohorts were the reference for a post hoc control simulation with a stronger burst signal. Without noise the simulated cost fell to $-0.021$, so the structure produces a cost of this size only at the observed noise level.
Adding adaptation or saturation, or a stronger burst signal, changed the simulated cost little. Editing a few burst flashes to other durations removed most of the simulated cost. When 3 of the 23 burst flashes were edited, the simulated cost fell from $-0.101$ to $-0.018$ (figure~\ref{fig:sim}B).

The analysis of recorded EEG tested whether information that the burst design could not determine was useful for decoding m-sequence trials.
In the pre-specified null-space replacement, adding that component from the fitted m-sequence response raised mean burst~$\to$~m-sequence accuracy from 0.722 to 0.797, a gain of 0.075 (95\% CI
0.031--0.119, $p=0.0078$), which exceeded the recovery threshold of 0.033. In a post hoc control, this gain exceeded
the gain from random null-space directions of equal norm in all 50 draws.
Because the replacement used a response estimated from m-sequence data, this is a diagnostic test of the proposed mechanism.
The converse comparison, for which the simulation predicts no gain, was not shown to stay below the threshold, so the recordings provide partial support for the simulation-based explanation.

At full amplitude, the converse replacement gained $+0.035$ (95\% CI $-0.019$ to $+0.092$). At 40\% amplitude it gained
$+0.075$ (95\% CI $+0.049$ to $+0.103$), although the structure predicts no gain there ($-0.0001$ in simulation).
At reduced amplitude, therefore, the identifiable flash response itself differed between the families.
At full amplitude, the data cannot separate such a difference in the identifiable response from the null-space account.
No constraint on the burst fit that uses no m-sequence data reached the recovery threshold of 0.033 (figure~\ref{fig:sim}C).
An onset-only response came closest ($+0.025$, 95\% CI $-0.036$ to $+0.088$; minimum detectable effect 0.100), and an offset-only response lost 0.204.
Shrinkage values between 0.01 and 0.6 left the burst~$\to$~m-sequence cost between $-0.139$ and $-0.128$.

\subsection{Comparison with unsupervised adaptation}
\label{sec:res_unsup}

The early comparison tested the fixed transferred model against unsupervised decoders over the first 10 target trials.
The session-wide hybrid comparison tested whether adding unsupervised adaptation improved on the fixed transferred
model. The tuned unsupervised decoder and the tuned hybrid configuration were designed post hoc, so comparisons
involving them are exploratory.

In the pre-specified comparison, the transferred model was more accurate than the untuned unsupervised decoder on Cabrera Castillos 2023.
Over the first 10 trials it was ahead by $+0.163$ (95\% CI $+0.072$ to $+0.253$) from
m-sequence to burst codes and by $+0.182$ ($+0.079$ to $+0.282$) from burst to m-sequence codes (Holm-adjusted $p=0.025$).
On Thielen 2021 the difference was $+0.001$ (95\% CI $-0.051$ to $+0.066$; Holm-adjusted $p=0.079$).

\begin{figure}[tbp]
\centering
\includegraphics[width=\textwidth]{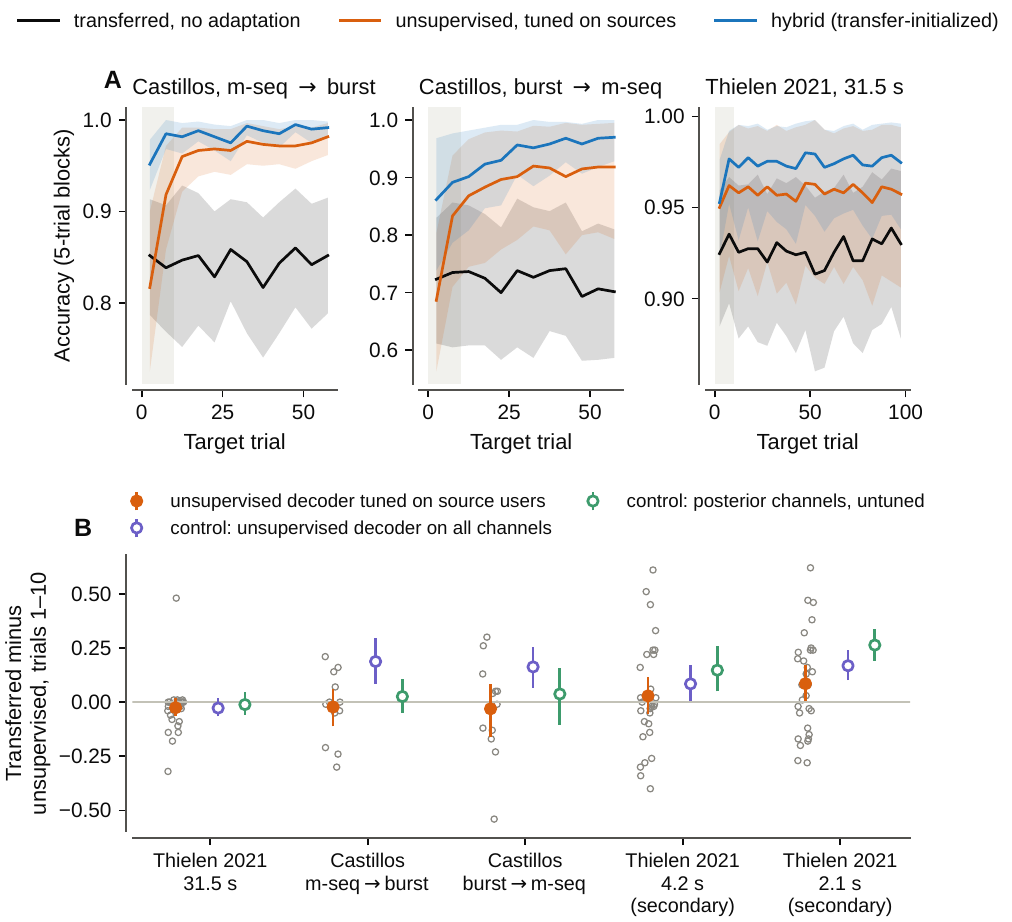}
\caption{Transferred model, tuned unsupervised decoder, and hybrid decoder. (A) Accuracy in five-trial blocks against
target trial, with 95\% bootstrap bands; the gray area marks the first 10 trials. (B) Transferred minus unsupervised
accuracy over the first 10 trials, for the tuned unsupervised decoder (filled) and two controls (open).}
\label{fig:unsup}
\end{figure}

This lead did not remain when the unsupervised decoder was tuned on the source users (figure~\ref{fig:unsup}).
The configuration that was selected most often for the tuned unsupervised decoder used a posterior channel set and smaller shrinkage than the transferred model in every setting.
Over the first 10 target trials, the tuned unsupervised decoder reached 0.956 on Thielen 2021
at 31.5\,s, and 0.868 and 0.760 in the two cross-subject cross-code directions of Cabrera Castillos 2023.
The transferred model was not more accurate in any of these three settings.
On Thielen 2021, the difference was $-0.026$ (95\% CI $-0.065$ to $+0.020$), and the signed-rank test favored the unsupervised decoder (Holm-adjusted $p=0.013$) although the interval of the mean difference included zero. On Cabrera Castillos 2023 the differences were $-0.023$ (95\% CI $-0.112$ to $+0.060$) from m-sequence to burst codes and $-0.031$ ($-0.160$ to $+0.086$) in the reverse direction.
On this dataset, the intervals do not exclude an advantage of 0.05 for the transferred model, and non-superiority at that margin was not established (largest $p=0.16$).
The results therefore show no detectable advantage of the transferred model, and on Cabrera Castillos 2023 they do not establish an ordering of the two methods.

Four points limit the scope of this comparison. First, only the unsupervised decoder was tuned. The transferred model kept all
channels and $\gamma=0.1$.
Second, on Cabrera Castillos 2023, the selection of channels, which was made without target labels, removed the lead: against an unsupervised decoder that used all channels, the transferred model led by $+0.188$ and $+0.163$.
Third, these results apply only to the three primary settings. At 2.1\,s windows on Thielen 2021, the transferred model led by $+0.085$ (95\% CI $+0.005$ to $+0.170$; Holm-adjusted $p=0.18$), and the unsupervised decoder overtook it after about 50 trials.
Fourth, the comparison was run with zero-phase filtering only.

In the pre-specified configuration, which used the channels and shrinkage of the transferred model, the hybrid decoder was more accurate over whole sessions than the transferred model in two of the three settings.
It exceeded the transferred model by 0.046 on Thielen 2021 and by 0.088 from m-sequence to burst codes (Holm-adjusted $p=2.7\times10^{-4}$ and $0.038$).
From burst to m-sequence codes the gain was not detectable ($+0.057$, 95\% CI $-0.033$ to $+0.150$; Holm-adjusted $p=0.62$), and over the first 10 trials of this setting, the mean accuracy of the hybrid was below that of the transferred model ($-0.085$, 95\% CI $-0.192$ to $+0.009$).
Over the first 10 trials, the hybrid exceeded the untuned unsupervised decoder by 0.222 and 0.097 in the two directions of Cabrera Castillos 2023 (Holm-adjusted $p=0.0049$ and $0.016$) and did not differ detectably from it on Thielen 2021 ($+0.032$; Holm-adjusted $p=0.83$).

In the tuned configuration, which was chosen post hoc, the hybrid was more accurate over whole sessions than the transferred model in all three settings.
It exceeded the transferred model by 0.048 (95\% CI 0.024--0.078) on Thielen 2021 and by 0.139 and 0.214 on Cabrera Castillos 2023 (Holm-adjusted $p\le0.0078$).
Over the first 10 trials, the hybrid was more accurate than the unsupervised decoder from m-sequence to burst codes (by 0.101, Holm-adjusted $p=0.012$).
It was not detectably different on Thielen 2021 ($+0.0087$; Holm-adjusted $p=0.16$) or from burst to m-sequence codes ($+0.117$; Holm-adjusted $p=0.064$).
In every 10-trial block, the tuned hybrid’s mean accuracy was at least as high as that of both other methods.
The hybrid was also less sensitive to wrong early labels.
Three wrong labels at the start, compared with three correct ones, cost the unsupervised decoder 0.316 (m-sequence~$\to$~burst), 0.330 (burst~$\to$~m-sequence), and 0.075 (Thielen 2021) of accuracy over the next 10 trials.
The same errors cost the hybrid 0.023, 0.113, and 0.0067.
One update took 2.7 to 17.7\, ms on one CPU core, and the stored state occupied 45 to 130\, kB.

\subsection{Decoding time and information transfer rate}
\label{sec:res_itr}

All rates in this section are theoretical and were computed offline. Unless an overhead is stated, they count only the decoding window.
On Thielen 2021, the per-user ITR of the transferred model peaked at 50.4\, bit/min at 2\,s windows, where its mean accuracy was 0.564, and that of the calibrated model peaked at 102.2\, bit/min at 1\,s, where its mean accuracy was 0.580. Computed from the mean accuracy, the peaks were 44.5 and 93.5\, bit/min.\
With an assumed selection overhead of 1\,s, the peaks computed from the mean accuracy were 29.6 and 53.8\, bit/min.
A margin-based stopping rule with a target accuracy of 0.95 reached 0.787 (95\% CI 0.715--0.855) on new users after a mean of 3.87\,s, so it did not meet the target accuracy of 0.95.
The rule also fell short on its own calibration data (0.867). Accuracy at the longest evaluated window (31.5\,s) was 0.926.

\subsection{Transfer between recording setups}
\label{sec:res_setup}

\begin{figure}[tbp]
\centering
\includegraphics[width=\textwidth]{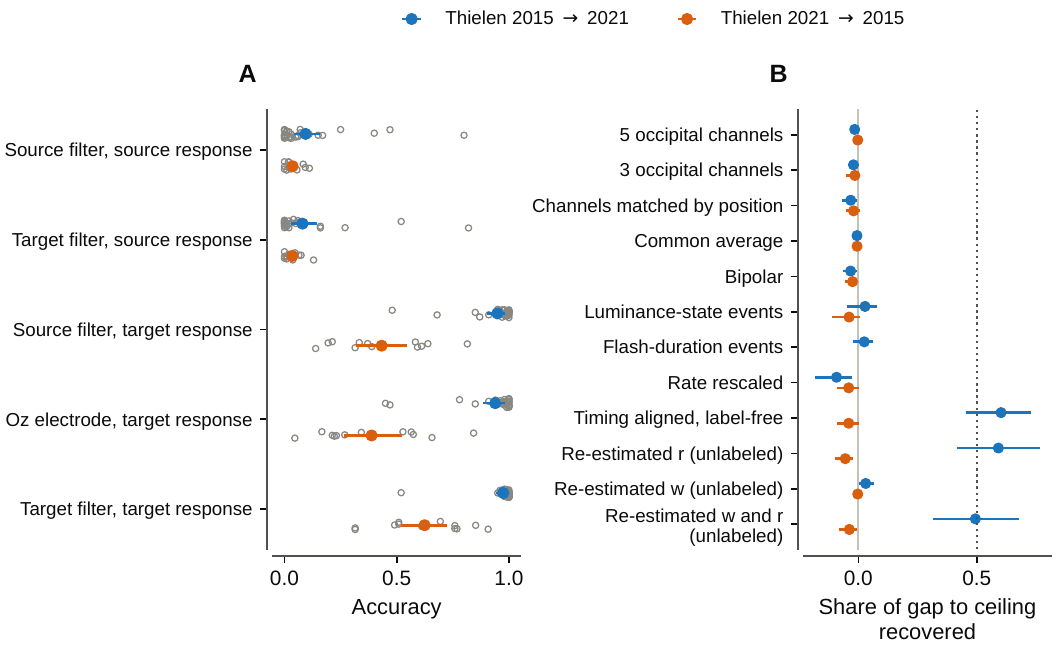}
\caption{Transfer between recording setups (blue: Thielen 2015~$\to$~2021; orange: the reverse). (A) Accuracy with
the spatial filter and the temporal response taken from the source or the target fit, and with Oz alone. (B) Share
of the gap between the transferred accuracy and the within-target ceiling recovered by each analysis; the dotted line
marks half of the gap.}
\label{fig:setup}
\end{figure}

Direct transfer between Thielen 2015 and Thielen 2021 was close to chance, far below the accuracy of a decoder
fitted on the target dataset (figure~\ref{fig:setup}).
Using the eight shared channels, mean accuracy was 0.094 from Thielen 2015 to Thielen 2021 (95\% CI 0.040--0.160,
median 0.025, one-sided $p=0.69$ against 0.05).
In the reverse direction, mean accuracy was 0.036 (95\% CI 0.016--0.059), compared with a chance level of 0.028
(0.015 for uniform guessing over the 65 candidates).
Models fitted to the target datasets using the same shared channels reached 0.975 and 0.624, respectively.

Exchanging the parameters between the source fit and the target fit pointed to the temporal response as the parameter that did not transfer (figure~\ref{fig:setup}A).
The source spatial filter combined with the target response decoded at 0.948 (Thielen 2015 to 2021) and 0.433 (the reverse direction), whereas the target filter combined with the source response stayed near chance (0.080 and\ 0.035).
The transferred filter was, however, not detectably better than a single Oz electrode: the differences were $+0.0093$ (95\% CI $-0.0157$ to $+0.0410$) from Thielen 2015 to 2021 and $+0.045$ ($-0.025$ to $+0.124$) in the reverse direction.

Channel subsets, re-referencing, and alternative event representations recovered none of the gap between the transferred accuracy and the within-target ceiling ($-0.04$ to $+0.03$; figure~\ref{fig:setup}B).
Aligning the timing of the source response by a label-free criterion recovered 0.602 (95\% CI 0.453--0.727) of that gap from Thielen 2015 to Thielen 2021, and re-estimating the response from unlabeled target trials recovered 0.591.
Neither approach recovered anything in the reverse direction ($-0.041$ and $-0.055$).
Within Thielen 2015, cross-subject transfer on the eight shared channels was itself partial (0.239 against a within-subject accuracy of 0.624), so the reverse direction is also limited by the target montage.
Montage, presentation rate, marker path, codes, and users changed together between the two datasets, so no single factor can be isolated.

\subsection{Control analyses}
\label{sec:res_controls}

The conclusions within a setup did not depend on the shrinkage value between 0.01 and 0.6; at $\gamma=0$ the fits on burst codes failed. Without shrinkage, transfer from
Thielen 2015 to Thielen 2021 reached 0.153, which is above chance but far below the within-target ceiling.

With the band-pass filter run causally, the cross-subject cross-code accuracies were about 0.05 lower, a change that did not remain significant after Holm correction.
The cross-subject accuracy on Thielen 2021 at 31.5\,s was practically unchanged (0.922 against 0.926).
The cross-subject cross-code accuracies on Cabrera Castillos 2023 fell by 0.050, to 0.794, from m-sequence to burst codes and by 0.051, to 0.671, in the reverse direction (95\% intervals of the differences $-0.082$ to $-0.019$ and $-0.085$ to $-0.015$;
$p=0.016$ and $p=0.017$; Holm-adjusted $p=0.063$ for both, over the four transfer accuracies).
Neither decrease was negligible by the rule fixed before the runs.
The calibrated references fell less, by 0.0056 for burst codes and by 0.021 for m-sequence codes, so the gap to calibration widened.
The resampling step remained non-causal, and the comparison with the unsupervised decoder was not repeated with causal filtering.
The causal-filter control therefore measures sensitivity to the temporal direction of the band-pass filter in offline replay.
It does not establish performance for a fully causal online pipeline.

In the pre-specified tests, the transferred model restricted to occipital channels was non-inferior to the full montage
at a margin of 0.05, with differences of $-0.023$ (95\% CI
$-0.044$ to $-0.005$) on Thielen 2021 and $+0.033$ ($-0.043$ to $+0.111$) from m-sequence to burst codes on Cabrera
Castillos 2023.

In the post hoc analysis, the cross-subject accuracy on Thielen 2021 was 0.950 with Euclidean alignment of the
covariances before pooling and 0.926 without it.
The two accuracies were identical in 13 of the 30 users, and the difference was not tested.

\begin{table}[tbp]
\centering
\caption{Accuracies and accuracy differences for the main comparisons, given as the mean over users with its 95\%
bootstrap confidence interval (CI) and the $p$-value of a two-sided Wilcoxon signed-rank test against the reference
value. For rows that span several settings, the mean is given as the range across settings, and the CI and $p$-value
are those of the setting with the largest Holm-adjusted $p$-value.}
\label{tab:claims_main}
\footnotesize
\setlength{\tabcolsep}{3pt}
\renewcommand{\arraystretch}{1.15}
\begin{tabularx}{\textwidth}{@{}r>{\raggedright\arraybackslash}X>{\raggedright\arraybackslash}p{0.125\textwidth}>{\raggedright\arraybackslash}p{0.175\textwidth}>{\raggedright\arraybackslash}p{0.125\textwidth}c@{}}
\toprule
 & Comparison & Mean & 95\% CI & Reference value & $p$ \\
\midrule
1 & Cross-subject accuracy, Thielen 2021 (mean over random 12-user pools) & 0.910 & 0.860 to 0.951 & chance (0.05) & $1.7\times10^{-6}$ \\
2 & Held-out codes, Thielen 2021 ($K=10$) & 0.924 & 0.878 to 0.960 & 0.25$^{a}$ & $1.7\times10^{-6}$ \\
3 & Cross-subject cross-code accuracy, m-sequence $\to$ burst & 0.844 & 0.779 to 0.908 & chance (0.25) & $4.9\times10^{-4}$ \\
4 & Cross-subject cross-code accuracy, burst $\to$ m-sequence & 0.722 & 0.604 to 0.833 & chance (0.25) & $4.9\times10^{-4}$ \\
5 & 0--300\,ms boxcar minus fitted response, m-sequence $\to$ burst & $-0.661$ & $-0.756$ to $-0.571$ & zero & $4.9\times10^{-4}$ \\
6 & User's own minus population spatial filter at matched training size (six settings) & $+0.023$ to $+0.116$ & $+0.061$ to $+0.144$ & zero & 0.037 \\
7 & User's own minus population temporal response within a code book (four settings) & $+0.023$ to $+0.113$ & $+0.034$ to $+0.122$ & zero & 0.015 \\
8 & Cost of the change of code family, burst $\to$ m-sequence & $-0.128$ & $-0.206$ to $-0.054$ & zero & 0.0098 \\
9 & Null-space replacement minus fitted burst response, burst $\to$ m-sequence & $+0.075$ & $+0.031$ to $+0.119$ & zero & 0.0078 \\
10 & Hybrid decoder in the configuration chosen post hoc minus transferred model over a session (three settings) & $+0.048$ to $+0.214$ & $+0.076$ to $+0.204$ & zero & 0.0078 \\
\bottomrule
\end{tabularx}

\smallskip
\raggedright\footnotesize $^{a}$Threshold fixed in the analysis plan, stricter than chance (0.05).
\end{table}

\section{Discussion}

A central result is that the timing of a c-VEP training code can determine which parts of the temporal response a reconvolution decoder can learn and reuse.
A model fitted on other users decoded held-out users and codes within a recording setup, but transfer accuracy depended on the direction of transfer between the tested code families.
The matched-size comparisons distinguished the effects of individual spatial and temporal estimates, while the identifiability analysis showed how the training stimulus can constrain the temporal estimate.

\subsection{Population temporal response and individual spatial filter}

At the largest matched training size in each setting, the target user's spatial filter improved accuracy over a population filter.
The target user's temporal response also improved accuracy within a code book, while its advantage was not detectable across the two tested code families.
These effects describe jointly fitted decoder parameters and should be interpreted in the context of the tested tasks and training budgets; they do not show that the physiological responses of different users are identical.

Individual spatial filters may help because electrode placement and individual anatomy affect how visual responses project to the scalp.
The gain from fitting the temporal response within a code book could reflect stable differences between users, or it could reflect features of the particular session and code book.
Every individual estimate came from the same session as the test trials, so the present design cannot separate these
explanations.
Calibrating only the spatial filter was more accurate than full calibration at the smallest training size, but less accurate than using no target data at that size, so the spatial-filter effect alone does not justify restricting calibration to that parameter.

\subsection{Identifiability and code design}

When each recorded offset follows its onset after the same delay $d$, the corresponding onset and offset regressors coincide over the overlapping lags.
For a kernel of length $L>d$, this relation guarantees at least $L-d$ ambiguous dimensions under the event and window conditions described in the Methods.
For the tested single-cycle burst matrix, the null space had exactly 28 dimensions, equal to this lower bound.
Repeating the burst sequence or editing single flashes restored full rank in the evaluated designs, although some directions remained weakly determined.
The singular spectrum is therefore more informative than rank alone when the aim is to recover kernels that will be used with different stimulus codes.

In simulations with the same true response in both code families, this ambiguity reproduced much of the accuracy loss
observed when transferring from burst to m-sequence codes.
The ratio of simulated to observed loss is a comparison of point estimates and should be interpreted in light of the
wide interval for the observed loss.
In recorded EEG, replacing the undetermined part of the burst response with that of an m-sequence fit improved decoding.
The converse replacement did not establish that the identifiable part was interchangeable between families,
particularly at reduced stimulus amplitude.
The recordings therefore support the proposed mechanism in part and leave room for additional differences between the
stimulus conditions.

In practice, the event design matrix can be inspected before recording, so that ambiguous or poorly determined response
components are detected in advance.
The overlap between onset and offset regressors can be reduced by varying the flash duration, and the improvement in
kernel recovery that this brings is illustrated by the edited-code simulations.
Whether the same changes improve decoding in newly collected EEG remains an empirical question.

\subsection{Transfer and unsupervised adaptation}

The fixed transferred model requires no target-user EEG for fitting, but it showed no detectable accuracy advantage over the source-tuned unsupervised decoder over the first 10 trials in the main comparisons.
Initializing adaptation with the transferred model improved session-wide accuracy relative to the fixed model alone and reduced sensitivity to early decoding errors in the tested perturbation.
The tuned hybrid configuration was selected post hoc, and its advantage over the unsupervised decoder alone was not consistent across settings.
These results support evaluating the transferred model as an initial estimate for adaptation.

\subsection{Recording setups}

Direct transfer between recording setups was close to chance, far below the accuracy of fitting on the target data.
Swapping the spatial filter and temporal response between the source and target fits implicated a mismatch in the fitted temporal response.
Timing alignment and re-estimation from unlabeled trials gave partial recovery in one direction, while montage, timing, stimulus design, and participant samples differed together.
The comparisons therefore establish a limit on direct reuse of the fitted model across the tested setups without isolating the cause of that limit.
The non-inferiority of occipital channel sets (section~\ref{sec:res_controls}) is compatible with low-channel wearable acquisition~\cite{ahmadi2019low,casson2019wearable,mihajlovic2014wearable}, including textile electrodes~\cite{rehman2025ubiquitous}, but whether responses transfer between such devices has not been tested.
Acquisition with few EEG channels is also important for wearable BCIs intended to support daily activities and rehabilitation outside laboratory and clinical settings~\cite{ochieze2023wearable,zare2025neuroflex, jalani2026lightweight, zhang2025exoskeleton}.

\subsection{Limitations}
\label{sec:limits}

The analyses replayed recorded trials offline and did not measure online selection performance.
Replacing zero-phase filtering with forward-only filtering reduced accuracy by about five percentage points in both cross-family directions, and the control did not evaluate a fully causal online pipeline.
The highest Gold-code accuracies were obtained with 31.5\,s trials, while accuracy was lower at shorter windows.
The cross-family and identifiability experiments used a cohort of 12 users, two code families, and four targets.
The matched-size effects describe same-session estimates, and the Thielen 2021 parameter comparisons used a fixed source pool that gave higher accuracy than the mean of the five random pools.
The shrinkage value was chosen after inspecting the data.
The simulations isolate one mechanism under specified assumptions, and the diagnostic experiment on recorded EEG used information from the family to which the burst response was transferred.

\section{Conclusion}

In c-VEP BCIs, each new user and each change in the code book can require a new calibration session, which limits their practical use.
This study examined which parameters of a reconvolution decoder can instead be taken from other users and other stimulus codes.
Within a recording setup, reconvolution models fitted on other users decoded new users and stimulus codes that were absent from training.
At matched training sizes, estimating the spatial filter from the target user's data consistently improved accuracy.
The benefit of estimating the temporal response from individual data was detectable within a code book and was not detectable across the two tested code families.
Fixed-duration flashes in the tested burst design prevented separate estimation of the onset and offset responses, reproducing much of the asymmetric transfer loss in the simulation and receiving partial support from the recorded EEG.
The event design matrix can be assessed before data collection to determine whether a code book supports the estimation of the response components required for transfer.

\section*{Acknowledgements}
We thank the authors of the Thielen 2015, Thielen 2021, and Cabrera Castillos 2023 datasets for making their recordings publicly available, and the developers of MOABB and PyntBCI.
This study was supported by the National Science Foundation under Grant No.~2501041.

\textit{AI disclosure statement.} Claude (Anthropic) was used to help write, refactor, document the analysis code, and to edit the manuscript.
The authors designed the study and analyses and reviewed, validated, and critically assessed all AI-assisted outputs.

\section*{Conflict of interest}
The authors declare no conflicts of interest.

\section*{Data availability statement}
The public EEG datasets analyzed in this study are available through the Mother of All BCI Benchmarks
(MOABB)~\cite{jayaram2018moabb}. The analysis code will be made available upon acceptance at\\
\url{https://github.com/SoroushZare/cvep-reconvolution-transfer}.

{\footnotesize\singlespacing
\bibliographystyle{unsrt}
\bibliography{references}
}

\end{document}